\documentclass[aps,prd,twocolumn,superscriptaddress,floatfix,nofootinbib,showpacs]{revtex4-2}

\usepackage{amsmath}
\usepackage{bm}
\usepackage{xcolor}
\usepackage{hyperref}
\usepackage{url}
\usepackage{graphicx}
\usepackage{amssymb}
\usepackage[amssymb]{SIunits}
\usepackage{natbib}
\usepackage{multirow}
\usepackage{cleveref}
\usepackage{simpler-wick}
\usepackage{booktabs}

\newcommand{\siv}{self-interacting neutrino}
\newcommand{\logG}{$\log_{10}(G_{\rm eff}\,{\rm MeV}^2)$}

\begin{document}

\title{Probing neutrino self-interactions with post-reionization 21 cm signals from future neutral-hydrogen intensity mapping experiments}

\author{Qianshuo Liu}
\affiliation{Department of Astronomy,
University of Science and Technology of China, Hefei 230026, China}
\affiliation{School of Astronomy and Space Science, University of Science and Technology of China, Hefei 230026, China}

\author{Chang Feng}
\altaffiliation{Corresponding author: changfeng@ustc.edu.cn}
\affiliation{Department of Astronomy,
University of Science and Technology of China, Hefei 230026, China}
\affiliation{School of Astronomy and Space Science, University of Science and Technology of China, Hefei 230026, China}

\author{Filipe B. Abdalla}
\affiliation{Department of Astronomy,
University of Science and Technology of China, Hefei 230026, China}
\affiliation{School of Astronomy and Space Science, University of Science and Technology of China, Hefei 230026, China}

\begin{abstract}
Theories attempting to address non-zero neutrino mass also indicate that neutrinos may have self-interactions which are important for studying new physics beyond the standard model. Although laboratory experiments have obtained precise measurements of neutrino masses with cutting-edge technologies, neutrino self-interactions remain a mystery. Future astrophysical and cosmological observations will achieve great sensitivities and can serve as a unique window to search for gravitational signatures of self-interacting neutrinos over broad spatial and temporal scales of matter fluctuations. However, it is quite challenging to detect these signatures since they are not only faint but possibly degenerate with other effects. So far, multiple datasets from cosmic microwave background (CMB) experiments have been analyzed and some upper bounds on the self-interaction strengths have been obtained. In addition to these achievements from the early-Universe measurements, we extend the study of self-interacting neutrinos to the late-Universe signatures with the future 21 cm intensity mapping observations of post-reionization epochs. We theoretically calculate the 21 cm power spectra at multiple frequency bands with the neutrino self-interaction model and perform Bayesian analysis to constrain the coupling strengths. We characterize the parameter shifts and degeneracies induced by nonzero self-interactions and study how neglecting these interactions in the inference model can bias recovered cosmological parameters. These parameter-bias directions can overlap with directions relevant to the Hubble and $S_8$ tensions. Moreover, we investigate the impact of instrumental settings on the neutrino constraints. The future 21 cm measurements from the late Universe may offer important insights into the exotic neutrino properties and shed light on the cosmological tensions.

\end{abstract}

\maketitle

\section{Introduction}

In the minimal Standard Model of particle physics, neutrinos are massless. However, neutrino oscillation experiments have established that at least two neutrino mass eigenstates are nonzero, requiring physics beyond the minimal Standard Model.
Laboratory experiments have already measured differenced mass squares with great precision~\cite{mass_sqr1,mass_sqr2} and may ultimately determine the neutrino mass hierarchy. Meanwhile, cosmological experiments have also achieved very stringent constraints on the sum of neutrino masses through small-scale structure suppression of free-streaming neutrinos~\cite{cosmo_nu_galaxy, numass_lensing,negmumass}. 

In the standard cosmological picture, relic neutrinos free stream after weak decoupling, with the late-time evolution also depending on their nonzero masses.
New theories beyond the standard model have been proposed to explain origins of neutrino mass problem while pointing to another possibility that neutrinos may have self-interactions~\cite{theory_selfinter,theory_selfinter2}. The neutrino self-interactions can introduce tight couplings in the early Universe and cause a delayed free streaming, thereby affecting the physical processes in both the early and late Universe and leaving unique imprints on astrophysical and cosmological observations, which will achieve sufficiently high sensitivities for exploring exotic signatures beyond the standard cosmological model~\cite{theory_selfinter2}.

Self-interacting neutrinos have also been investigated in connection with discrepancies between cosmological parameters inferred from different datasets~\cite{cosmotensions,cosmotensions2}, including the Hubble and $S_8$ tensions~\cite{hubbletension,cosmotensions2,s8tension,s8tension2}. 
In particular, the Hubble constant inferred from the cosmic microwave background (CMB) is significantly smaller than that of the local Universe measurements whereas matter fluctuations within an 8 Mpc sphere inferred from the CMB are significantly larger than that of the late-Universe measurements. Despite concerns for systematic issues, we can not overlook new effects, such as the \siv s, which can partially alleviate these tensions.  

To date, the effects of \siv s have been theoretically investigated for the early-Universe CMB signatures~\cite{theory_selfinter2} since they can introduce characteristic effects on photon-baryon plasma~\cite{act_siv}. 

Specifically, the neutrinos are tightly coupled in the very early Universe and only start free-streaming after the decoupling epoch. Therefore, the free-streaming epoch for neutrinos is delayed due to the self-interactions, which modify the evolution of cosmological perturbations and can also
alter the phase shift of the photon-baryon oscillations. The free-streaming neutrinos propagate much faster than the photon-baryon fluid and can gravitationally pull the sound waves. The resulting phase shift can shift the positions of the acoustic peaks and affect the cosmological parameters inferred from the CMB. In contrast, self-interacting neutrinos behave like a fluid before the decoupling epoch and suppress the usual phase shift induced by free-streaming neutrinos.
This can open parameter degeneracies that allow different values of the inferred sound horizon and Hubble constant, although the mechanism is different from the background modification produced by the early dark energy model that is proposed to solve the Hubble tension~\cite{ede}. The theory of \siv s provides a natural solution to the Hubble tension problem without introducing extra particles.

Moreover, earlier analyses with the Planck and Atacama cosmology telescope (ACT) CMB data obtained stringent limits on the neutrino interaction strengths which exhibit bimodal peaks in the posterior distributions~\cite{francis_siv,act_siv}. These analyses also found that the strong-interaction scheme can simultaneously alleviate both the Hubble and $S_8$ tensions.

Different from the CMB which can mainly trace the early-Universe signatures, the future 21 cm intensity mapping (IM) experiments targeting the post-reionization epochs will obtain multifrequency 21 cm signals to probe the \siv s since they can either amplify or suppress the matter clustering depending on the spatial scales. Such a characteristic modulation can possibly differentiate the \siv s from the free-streaming neutrinos that can only introduce structure suppression at small scales.

This work is complementary to recent forecasts based on the 21 cm signal during cosmic dawn and the dark ages~\cite{jointcmband21cm}, because the present work instead targets post-reionization neutral-hydrogen (HI) intensity mapping at low redshift. The relevant observable is therefore the late-time fossil imprint of the early neutrino free-streaming transition on the matter transfer function~\cite{theory_selfinter2,jointcmband21cm}.

In this work, we study the signatures of \siv s using the 21 cm signals from the post-reionization epochs and forecast the constraints on the neutrino self-coupling strengths. The structure of this work is as follows. We describe the theoretical model with \siv s\, in Sec. \ref{theory} and the Bayesian inference method in Sec. \ref{bayesian}. We show the results in Sec. \ref{results_disc} and investigate the cosmological tension issue in Sec. \ref{solutionfortensions}. We also vary instrumental parameters and forecast the constraints for the \siv\,model in Sec. \ref{futureconstraints}. We conclude in Sec. \ref{conclusion}.

\section{Signatures of self-interacting neutrinos on the HI intensity mapping}
\label{theory}
We assume that the neutrino-neutrino interaction can be quantified by a single parameter $G_{\rm eff}$~\cite{theory_selfinter2}, which describes the neutrino scattering rate as 
\begin{equation}
\Gamma_{\nu} \sim G_{\mathrm{eff}}^{2} T_{\nu}^{5},
\end{equation}
where $G_{\mathrm{eff}}$ is the effective coupling strength and $T_{\nu}$ is the neutrino temperature. A typical interaction strength is $G_{\mathrm{eff}} = 10^{-4}\mathrm{MeV}^{-2}$.

The scaling $\Gamma_\nu\propto G_{\rm eff}^2T_\nu^5$ corresponds to the heavy-mediator, four-fermion or contact-interaction regime. Schematically, for a mediator of mass $m_\phi$ and neutrino coupling $g_\nu$, one has $G_{\rm eff}\sim g_\nu^2/m_\phi^2$ when the mediator is sufficiently heavy compared with the characteristic neutrino energies. In this work $G_{\rm eff}$ is used as a phenomenological parameter controlling the epoch at which neutrinos begin to free stream.

A nonzero interaction modifies the collision term in the neutrino Boltzmann hierarchy. We follow the treatment in~\cite{theory_selfinter2} and use a modified implementation based on \texttt{CLASS-PT}~\cite{classpt} to generate the perturbation evolution in the presence of neutrino self-scattering. For elastic neutrino self-scattering, energy and momentum conservation imply that at fixed particle content and masses the homogeneous neutrino energy density is unchanged; therefore $G_{\rm eff}$ only modifies the perturbation evolution rather than directly changing the background expansion history. We assume that the 21 cm signals can trace the dark matter distributions and calculate the statistics of the matter fluctuations through the angular power spectrum, which is a two-point correlation function of the projected 21 cm fields. In this work, we consider a future 21 cm intensity mapping (IM) experiment focusing on the post-reionization epochs. 

For each narrow-band channel of the 21 cm IM experiment, the projected field is a weighted summation of the 21 cm emission. We can determine the weighting function, or the redshift window $W_{\nu}(z)$ at a specific frequency $\nu$ for a given instrumental setting. In this work, we assume a Gaussian window for each frequency band with the peak and width corresponding to the band center and half of the bandwidth, respectively. With these definitions, we can write down the expression for the 21 cm power spectrum measured at two frequencies $\nu_A$ and $\nu_B$ as 
\begin{equation}
C^{\nu_A\times\nu_B}_\ell = \int dz  \frac{H(z)}{c\chi^2} T_b^2(z) W_{\nu_A}(z)W_{\nu_B}(z)P(k,z),
\end{equation}
where we set $b_{\rm HI}=1$ throughout this work and $T_b(z)$ is the mean brightness temperature~\cite{philbull}, which is defined as 
\begin{equation}
T_b(z) = 0.188h \Omega_{\rm HI}(z) \dfrac{(1+z)^2
}{E(z)} {\rm K}.
\end{equation}
Here, $E(z)$ is a dimensionless Hubble parameter determined by the ratio between the Hubble parameter $H(z)$ at a redshift $z$ and the Hubble constant $H_0$ ($h=H_0/100 {\rm km/s/Mpc}$). The parameter $\Omega_{\rm HI}$ is the HI energy density fraction assumed to be a constant, i.e., $\Omega_{\rm HI}=6.2\times 10^{-4}$~\cite{omegahi}, and $P(k)$ is the matter power spectrum. Here, the parameter $c$ refers to the light speed, $\ell$ denotes the multipole and $k$ is the wavenumber. In this work, we assume that each frequency band has a broad bandwidth so the Limber approximation can be adopted to calculate the power spectrum with the relation $k=\ell/\chi(z)$ where $\chi(z)$ is the comoving distance at redshift $z$~\cite{limber}. The matter power spectrum contains the information from both the dark matter and neutrinos which are both affected by the self interactions. 

For the neutrino sector, we only consider one massive neutrino and do not include other massless species. We choose the fiducial parameter set as $(N_{\rm ncdm} = 1, m_{\rm ncdm} = 0.06\,{\rm eV}$, $\rm{deg}_{\rm ncdm} = 3$, $N_{\rm ur} = 0)$ where `$\mathrm{ncdm}$' refers to non-cold dark matter, `$\mathrm{deg}$' refers to the degeneracy factor of each massive neutrino species, `$\mathrm{ur}$' refers to ultra‑relativistic species. The sum of neutrino masses is $ \sum m_{\nu}  = \mathrm{deg}_{\rm ncdm} m_{\rm ncdm}=0.18\,{\rm eV}$ and the effective number of relativistic species $N_{\rm eff}=3.044$. We choose the other cosmological parameters $\bm{\theta} =  \{  \omega_b,\omega_c,H_0,\ln(10^{10}A_s),n_s,\tau, \log_{10}(G_{\rm eff}\,{\rm MeV}^2),\sum m_\nu \}$ with the Planck measurements~\cite{pk2018}. We construct the mock data for the 21 cm observations for a few given interaction strengths at different frequencies, such as $\hat{C}_{\ell}^{\rm HI, \nu_A\times\nu_B}=C_{\ell}^{\rm HI, \nu_A\times\nu_B}(G_{\rm eff}^{\ast})$.

\section{Bayesian parameter inference}
\label{bayesian}
%exp setting
We consider a CMB-S4-like experimental configuration with a white-noise level $\Delta_T=1\mu {\rm K}'$ and resolution $\theta=1'$~\cite{cmbs4} and assume a sky fraction $f_{\rm sky}=0.25$ on which both the CMB and HI IM are observed. For the 21 cm experiment, we assume that the frequency coverage is $900<\nu<1200$ MHz with a bandwidth of $\Delta\nu=10$ MHz and $N_{\nu}=31$ narrow radio bands. We also assume a white noise component deconvoluted by a Gaussian beam profile with a $30'$ FWHM. The amplitude of the noise component is thus fixed by comparing it with the 21-cm power spectra at $\ell=300$ where the noise component reaches the same level as the signal and it becomes subdominant in the linear scales. We generate 21-cm mock power spectra at a multipole range $10<\ell<\ell_{\max}(\nu)$ with $\Delta\ell=1$ and a frequency-dependent $\ell_{\max}(\nu)$. To minimize possible modeling errors introduced by the nonlinear matter power spectra derived with \texttt{halofit}, we impose on $\ell_{\max}$ the restrictions specified by $(C_\ell^{+\rm nonlinear}-C_\ell^{\rm linear})/C_\ell^{\rm linear}\simeq0.05$ at each frequency. Here, $C_\ell^{\rm linear}$ and $C_\ell^{+\rm nonlinear}$ refer to 21-cm power spectra calculated from the linear-only and non-linear-included matter power spectra, respectively. 

The likelihood function of the 21 cm power spectra can be expressed as
\begin{eqnarray}
&&-2\ln \mathcal{L}_{\rm HI}(\textbf{P})\nonumber\\
&=&\displaystyle\sum_{\ell}[{\textbf x}_{\ell}^{\rm obs}-{\textbf x}_{\ell}^{\rm model}({\textbf P})]^T\mathcal{C}^{-1}_{\textbf{x}}[{\textbf x}_{\ell}^{\rm obs}-{\textbf x}_{\ell}^{\rm model}({\textbf P})],\label{loglike}
\end{eqnarray}
where the vector $\textbf{x}_{\ell}$ denotes the HI power spectra at different frequency pairs $\nu_A\times\nu_B$, i.e., $\textbf{x}_{\ell}=(C^{\nu_{A_1}\times\nu_{B_2}}_{\ell}, C^{\nu_{A_2}\times\nu_{B_2}}_{\ell},...,C^{\nu_{A_N}\times\nu_{B_N}}_{\ell})^T$, and $\mathcal{C}_{\textbf{x}}$ is the covariance matrix of the power-spectrum vectors $\textbf{x}$.

We neglected off-diagonal elements of the 21 cm covariance matrix since the bandwidth assumed in this work is large enough to eliminate the correlations among neighboring frequency bands~\cite{ula1}. Thus, the power spectrum errors at frequency $\nu_i$ become
\begin{equation}
(\Delta C^{\nu_i}_{\ell})^2=\frac{2}{(2\ell+1)f_{\rm sky}\Delta\ell}[C^{{\rm HI},\nu_i}_{\ell}+N^{{\rm HI},\nu_i}_{\ell}]^2,\label{knox}
\end{equation}
and the likelihood function is reduced to
\begin{equation}
-2\ln \mathcal{L}_{\rm HI}(\textbf{P})=\displaystyle\sum_{\ell} \sum_{\{\nu_i\}}\Big[\frac{C^{\nu_i, \rm obs}_{\ell}-C^{\nu_i, \rm model}_{\ell}(\textbf{P})}{\Delta C^{\nu_i}_{\ell}}\Big]^2.\label{loglike}
\end{equation}

\begin{figure*}
\includegraphics[width=16cm]%{compare_geff_m4_k_0p1_1_10_new12.pdf}
{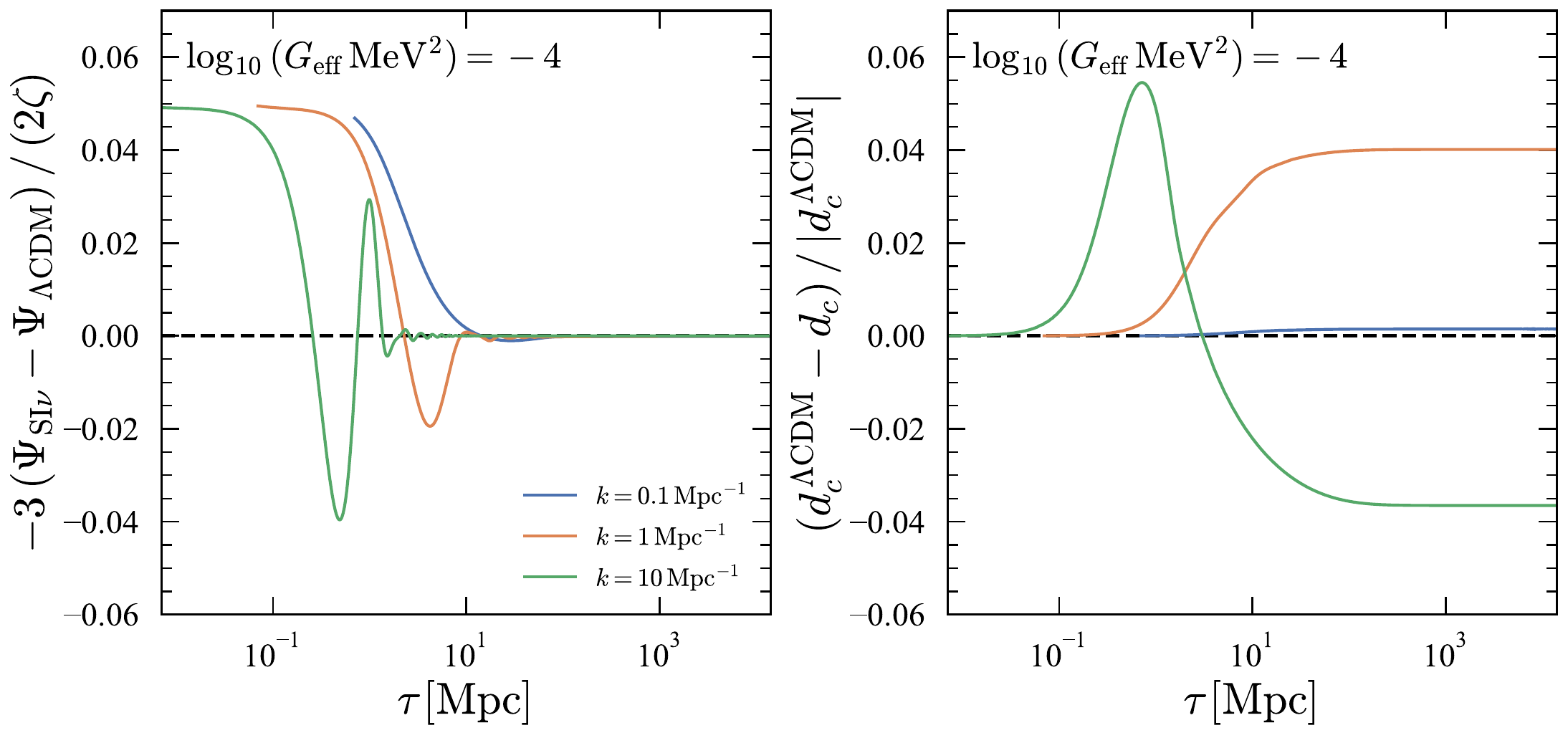}
\caption{Impact of self-interacting neutrinos on both the gravitational potential $\Psi$ (left) and dark matter perturbations (right). We consider three characteristic fluctuation modes at $k=0.1, 1, 10$ ${\rm Mpc}^{-1}$. The dark matter fluctuations are described as $d_c(k,\tau) = \delta_{\rm CDM}(k,\tau)-3\Psi(k,\tau)$ at any wavenumbers $k$ and conformal time $\tau$. Here $\Psi$ and $\delta_{\rm CDM}$ denote the gravitational potential and the dark matter density contrast predicted by the $\Lambda$CDM model. And $\zeta$ is the primordial curvature perturbation.}
\label{fig_potential_k}
\end{figure*}

We also generate CMB $TT$, $TE$ and $EE$ power spectra from \texttt{CLASS-PT} at given interaction strengths $G_{\rm eff}^{\ast}$ to construct the CMB mock data $\hat C_{\ell}^{TT/EE/TE}(G_{\rm eff}^{\ast})$. %We introduce the vector $\textbf{x}=(C_{\ell}^{TT}, C_{\ell}^{TE}, C_{\ell}^{EE})^T$ 
We introduce the vector $\textbf{x}=(C_{\ell}^{TT}, C_{\ell}^{EE}, C_{\ell}^{TE})^T$ and calculate the noise power spectra with the CMB-S4-like specifications. Here, the superscript ``$T$" denotes the matrix transpose. The power spectrum covariance can be theoretically calculated as
\begin{equation}
\begin{aligned}
\mathcal{C}^{\rm CMB} &=
\frac{2}{(2\ell+1) f_{\rm sky}\Delta \ell} \times \\[4pt]
&\quad
\begin{pmatrix}
(\widetilde{C}_\ell^{TT})^2 & (C_\ell^{TE})^2 & \widetilde{C}_\ell^{TT} C_\ell^{TE} \\[4pt]
(C_\ell^{TE})^2 & (\widetilde{C}_\ell^{EE})^2 & \widetilde{C}_\ell^{EE} C_\ell^{TE} \\[4pt]
\widetilde{C}_\ell^{TT} C_\ell^{TE} & \widetilde{C}_\ell^{EE} C_\ell^{TE} &
\dfrac{\widetilde{C}_\ell^{TT} \widetilde{C}_\ell^{EE} + (C_\ell^{TE})^2}{2}
\end{pmatrix}
\end{aligned}
\end{equation}
where $\widetilde{C}_\ell^{TT} = C_\ell^{TT} +  N_\ell^{TT}$ and $\widetilde{C}_\ell^{EE}  = C_\ell^{EE} +  N_\ell^{EE}$.
The CMB likelihood function is thus
\begin{equation}
    -2\ln \mathcal{L}_{\rm CMB}(\textbf{P})=[\hat{\textbf{x}}-\textbf{x}(\textbf{P})]^T \mathcal{C}^{\rm CMB, -1} [\hat{\textbf{x}}-\textbf{x}(\textbf{P})].
\end{equation} 
Multipole ranges considered for $C^{TT}_{\ell}$, $C_\ell^{EE}$ and $C_\ell^{TE}$ are $2 \le \ell \le 2500$, $2 \le \ell \le 1996$, and $30 \le \ell \le 1996$, respectively, following the multipole ranges adopted in the Planck measurements~\cite{pk2018}. We assume that the low-$\ell$ CMB power spectra are Gaussian distributed but have checked that the joint constraints on the parameters are not changed by assuming a Wishart distribution for the low-$\ell$ CMB data which is limited by the cosmic variance~\cite{wishart}.

The self-interacting neutrinos can affect both early and late-time evolutions so we can get better constraints on the self-interacting strength by combining the two datasets with the joint likelihood function $ {\cal L}_{\rm tot}  = {\cal L}_{\rm HI}{\cal L}_{\rm CMB}$.

\begin{figure*}
\includegraphics[width=16cm]%{261102differGeff_z04_ell2000newnew6.pdf}
{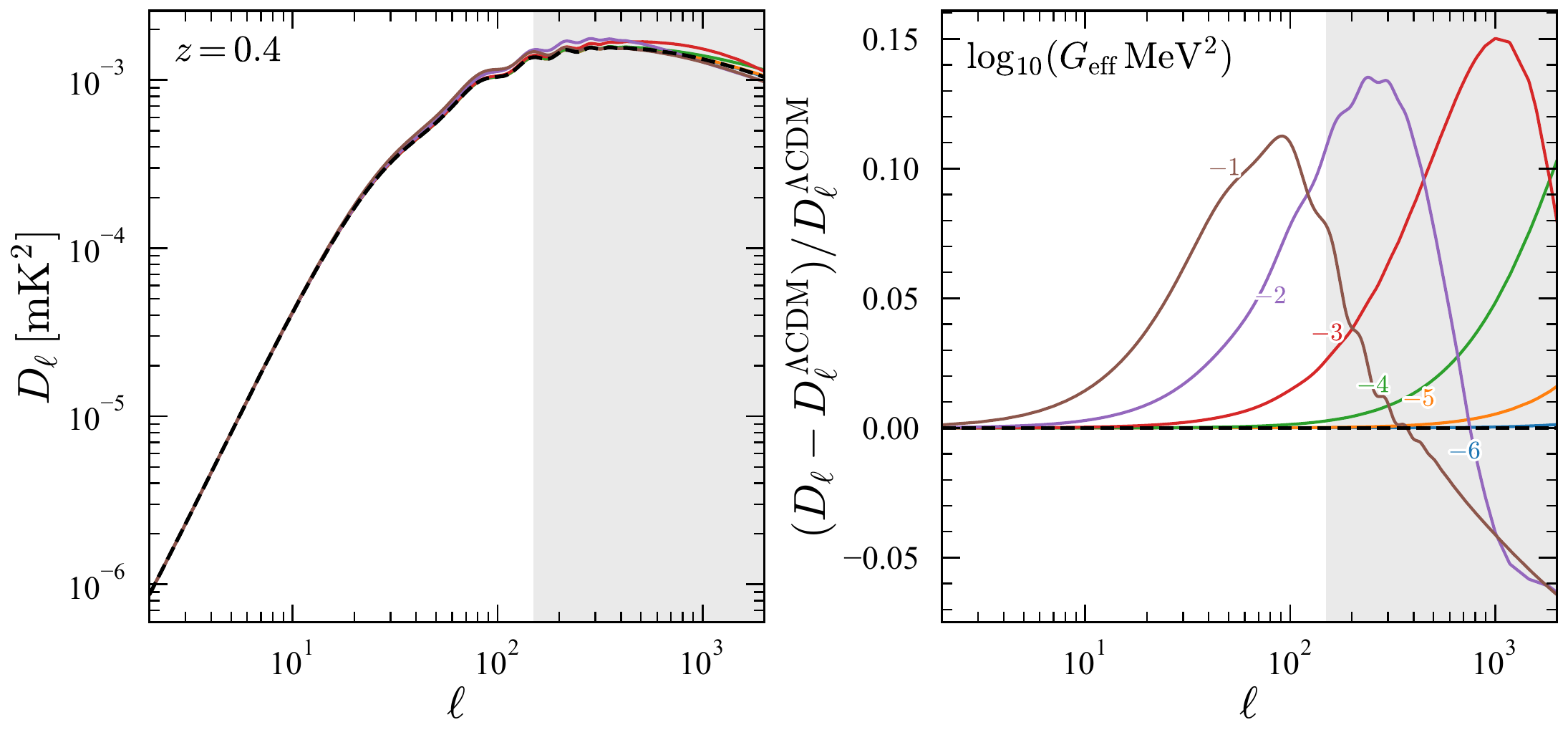}
\caption{HI angular power spectra at $z=0.4$ for different values of the interaction strengths \logG. We show the fractional power-spectrum differences between the self-interacting neutrino models and the $\Lambda$CDM model in the right panel. There is an interesting shift of the power spectra due to the delayed neutrino decoupling time. The shaded region refers to the nonlinear part of the power spectrum. Here, $D_{\ell}=\ell(\ell+1)C_\ell/(2\pi)$.}
\label{fig1clGeff}
\end{figure*}

\begin{figure*}
\includegraphics[width=16cm]%{260804differz_geff2_ell2000newnew9.pdf}
{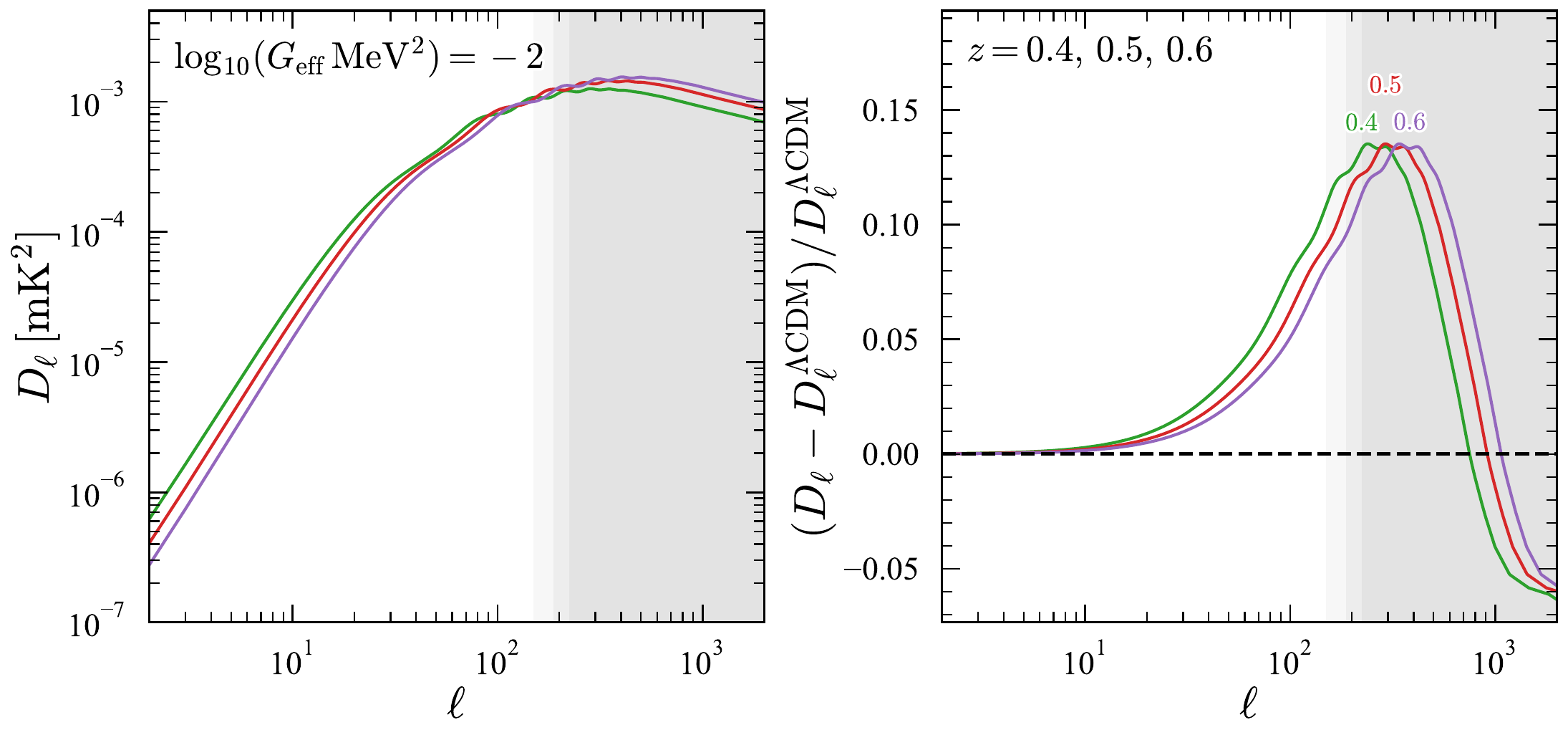}
\caption{Redshift evolution of the HI angular power spectra at a fixed interaction strength \logG = -2. The fractional differences between the self-interaction neutrino model and the $\Lambda$CDM are mainly contributed by the increased comoving distances. The $\ell_{\rm max}$ for different frequencies are different as denoted by the shaded regions.}
\label{fig2clZ}
\end{figure*}

\section{Results and discussions}
\label{results_disc}
The principal effects of the elastic neutrino self-interactions considered here occur in the perturbations. Before the onset of free streaming, collisions suppress neutrino anisotropic stress and modify the evolution of the metric potentials. This changes both the phase and amplitude of photon-baryon acoustic oscillations in the early Universe and leaves a scale-dependent imprint on the subsequent matter transfer function. At fixed neutrino masses, effective number of relativistic degrees of freedom $N_{\rm eff}$, and background cosmological densities, delaying free streaming does not by itself modify the homogeneous radiation density or shift matter-radiation equality.

In addition, the self-interacting neutrinos can affect the gravitational potentials $\Phi$ and $\Psi$. During the tight-coupling epoch, the anisotropic stress $\sigma$ that would have been created by the free-streaming neutrinos disappeared, resulting in equal potentials $\Phi\sim \Psi$ since $\Phi-\Psi\sim \sigma$. In addition, both potentials are slightly higher than that of the $\Lambda$CDM model~\cite{theory_selfinter, theory_selfinter2}. 

To illustrate the impact of the self-interacting neutrinos, we can study three characteristic Fourier modes of the metric perturbations, i.e., the short-wavelength (SW), the intermediate wavelength (IW) and the long-wavelength (LW) modes, corresponding to $k=10, 1, 0.1\,{\rm Mpc}^{-1}$ in the left panel of Fig. \ref{fig_potential_k}. The dark matter perturbations at these three wavenumbers are shown in the right panel. The green line in the left plot shows that the SW mode will roll down the higher potential when it enters the horizon and will keep oscillating when it reaches the minimum. The dark matter fluctuations experience an integrated effect of the potentials. Therefore, this process will first amplify the dark matter fluctuations since they experience a higher potential at the horizon entry, but will damp the dark matter fluctuations consequently due to the oscillations before the neutrino decoupling. The IW mode (the yellow line) is quite special since the neutrinos start to decouple when it enters the horizon, so the IW mode will just roll down the potential and amplify the dark matter fluctuations afterwards. The LW mode (the blue line) enters the horizon when the neutrinos are decoupled so will behave like a $\Lambda$CDM scenario and the dark matter fluctuations will keep unchanged.  

The impact of the self-interacting neutrinos can either amplify or suppress the matter clustering depending on the scales. This is a big distinction from the free-streaming neutrinos, as well as other exotic physics such as the ultralight axions~\cite{ula1,ula2}.

In Fig. \ref{fig1clGeff}, we show the 21-cm power spectra at a fixed redshift $z=0.4$ in the left plot. In the right plot, we show the power spectrum difference calculated by assuming the self-interaction model and the $\Lambda$CDM model while varying the interaction strengths from \logG$=-6$ to $-1$. As the interaction strength increases, the neutrino decoupling time is further postponed and the IW mode should be shifted toward longer wavelengths since they enter the horizon much later, resulting in a smaller peak $k$ of the IW mode. Meanwhile, the redshift is fixed so the comoving distance is fixed as well. According to the Limber approximation $\ell=k\chi$, we can find that the peak multipoles will decrease as the interaction strength increases.

In Fig. \ref{fig2clZ}, we show different 21 cm power spectra at a fixed interaction strength. In this scenario, the decoupling time is fixed so the peak $k$ value of the IW mode is also fixed. As the redshift increases, the comoving distance increases and the 21 cm power spectra will be shifted to larger multipoles.

\begin{figure*}
\includegraphics[width=8.9cm]%{fisher_10p_HI14_CMB14_g23.pdf}
{4.pdf}
\includegraphics[width=8.9cm]%{Dl_diff_z0.2_omch28new11.pdf}
{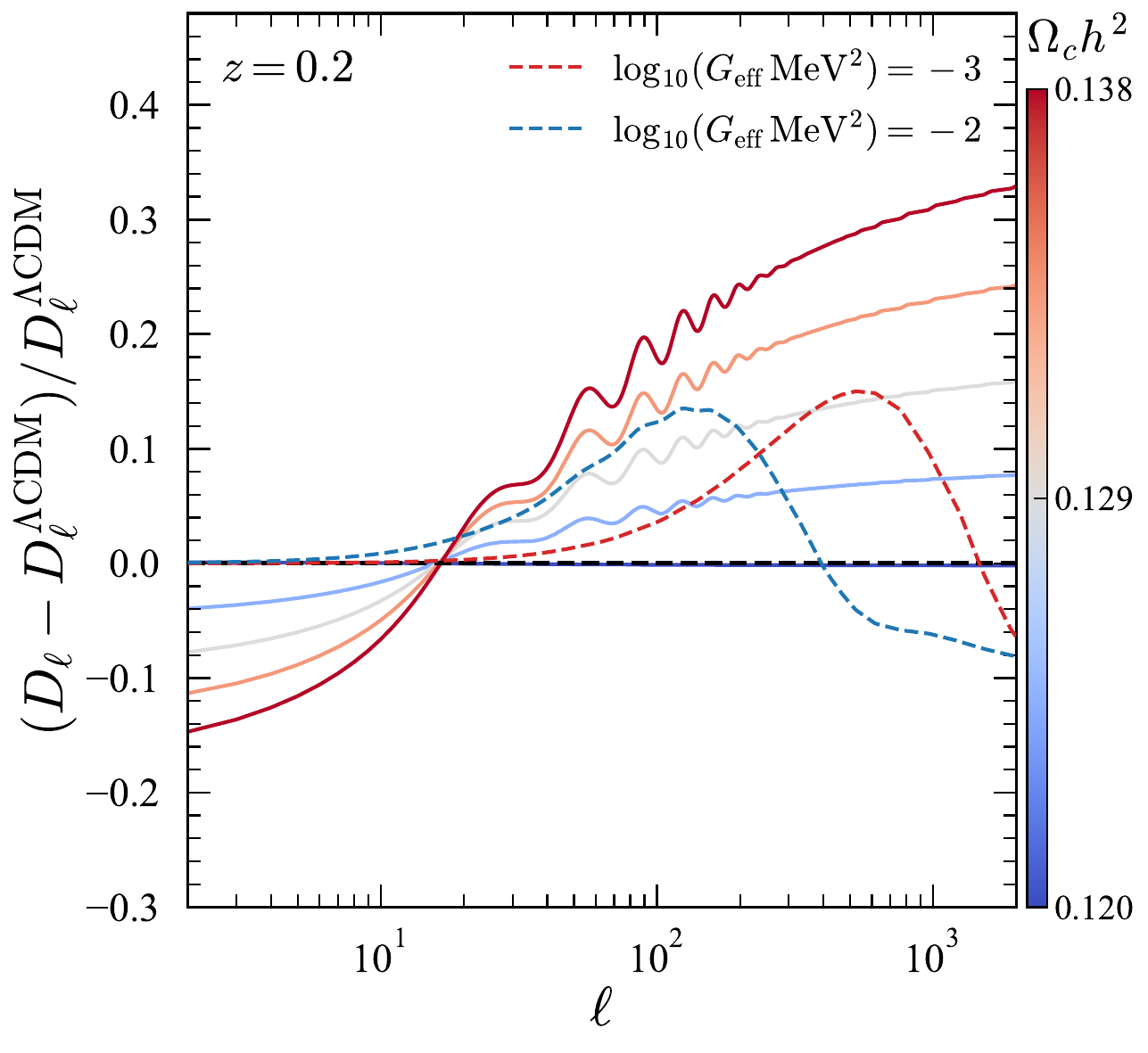}
\caption{Parameter constraints from the joint HI+CMB mock datasets. We show the results from two interaction strengths at \logG\, = $-3$ and \logG\, = $-2$, which are assumed in the mock data, in red and blue lines, respectively. Here, $\alpha_s=\ln(10^{10}A_s)$. We consider \logG\, as a free parameter in the model and refer to its difference from the fiducial values as $\Delta=\log_{10}(G_{\rm eff}\,{\rm MeV}^2)-\log_{10}(G^{\ast}_{\rm eff}\,{\rm MeV}^2)$.}
\label{deg_cdm_siv}
\end{figure*}

With the mock datasets for CMB and 21 cm observations, we test the parameter inference using the Bayesian approach. In the left plot of Fig. \ref{deg_cdm_siv}, we show the parameter posterior distributions at two representative self-interacting strengths with the Markov chain Monte Carlo (MCMC) analysis, verifying that the neutrino interacting signals are correctly injected and the inference pipeline is unbiased.

The degeneracy directions between the cold-dark-matter (CDM) energy-density fractions and the interaction strength are different for two mock datasets. The parameter pair $\Omega_c h^2\mbox{-}$\logG\, is anti-correlated when \logG\,= $-3$ but is correlated when \logG\,= $-2$. We can use the power spectra in the right plot to explain this difference. As we can see from the right plot, the matter fluctuations have longer times to gravitationally cluster as the matter-radiation equality is much earlier due to the increased CDM fractions, thus, a higher CDM fraction can boost the matter clustering. For the HI frequency range considered in this work, the typical $\ell_{\max}$ is approximately 100. For the scenario with \logG\, = $-3$, the red dashed line is monotonically increasing at $\ell<100$ as the CDM clustering increases, yielding an anti-correlation between them. However, for the scenario with \logG\, = $-2$, the decoupling time is delayed so the peak of the clustering is shifted to smaller multipoles. The matter power spectrum will obtain a decrease at $\ell>100$, yielding a correlation between $\Omega_ch^2$ and \logG.

The recent measurements of dark energy spectroscopic instrument (DESI) found a negative neutrino mass which has been attributed to an increasingly smaller $\tau$ inferred from the Planck low-$\ell$ power spectra~\cite{negmumass,negnumass_sol1,negnumass_sol2}. We find that the degeneracy between the self-interacting strength \logG\ and the optical depth $\tau$ is broken with the HI IM data included. However, there is an interesting correlation between \logG\ and the sum of the neutrino masses, indicating that a nonzero $G_{\rm eff}$ may potentially increase $\sum m_{\nu}$. 

\section{Self-interacting neutrino as a solution to cosmological tensions}
\label{solutionfortensions}

\begin{figure*}
\includegraphics[width=8.9cm]
{6.pdf}
\includegraphics[width=8.9cm]
{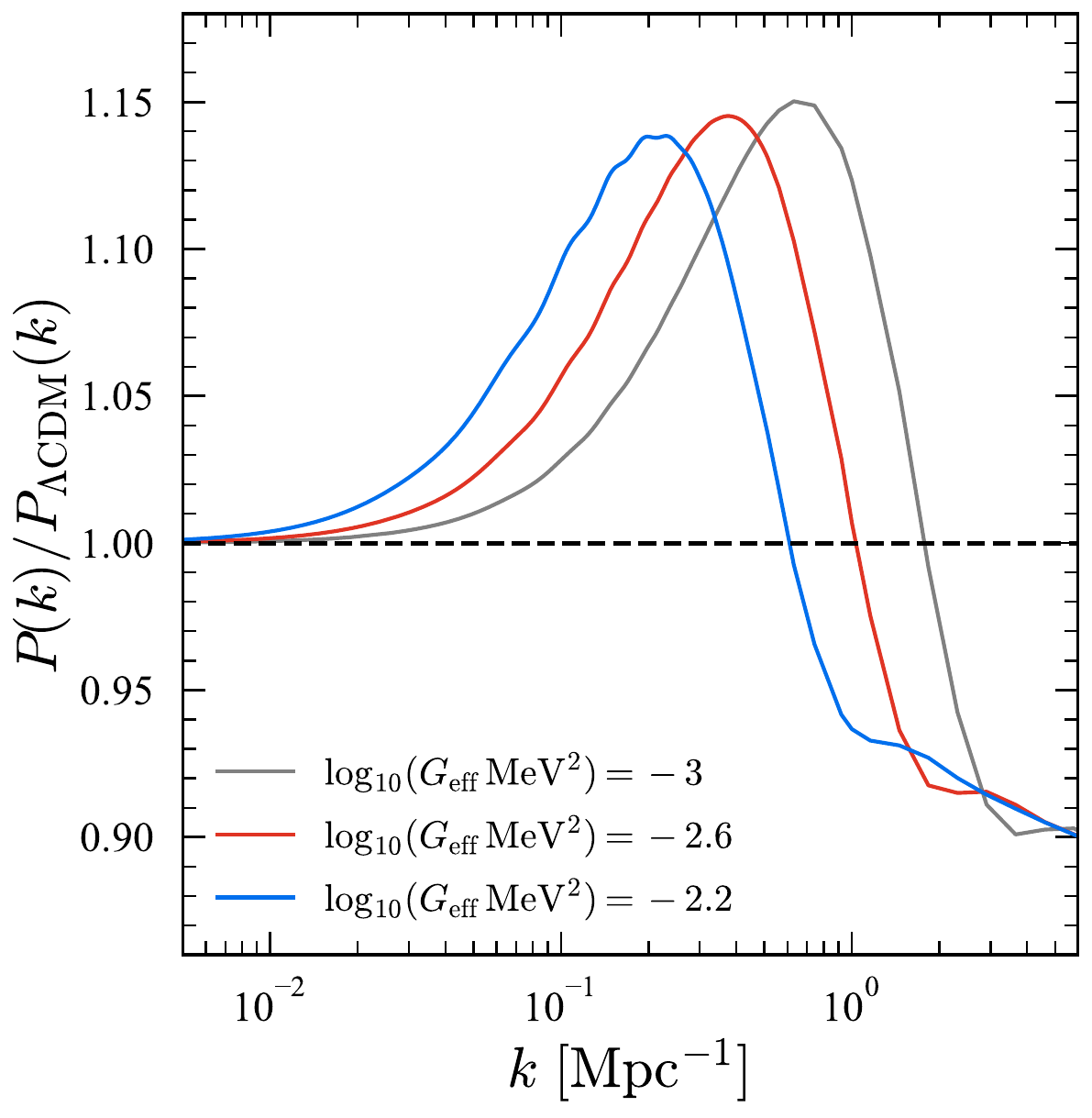}
\caption{Inferred parameters from the HI mock data and biases due to nonzero self-interacting strengths. For the HI multifrequency mock power spectra, we adopt fiducial values $h, \sigma_8$ consistent with the late-Universe measurements. The parameter biases depend on the injected interaction strengths \logG\, in the mock data and can manifest interesting patterns, which may help alleviate the cosmological tensions.}
\label{bias_local_all}
\end{figure*}

For the previous calculations, we assumed that the cosmological model for the mock data is known so the fiducial values can be correctly recovered. However, if neutrino self-interactions are present in the true cosmology but omitted from the inference model, the resulting model mismatch can introduce biases in the recovered cosmological parameters. In Fig. \ref{bias_local_all}, we perform a test to check the bias introduced by different levels of interactions assumed in the mock data. We generate different mock datasets with different \logG\, but fit the mock data with $\Lambda$CDM models for which the three parameters including the Hubble constant, baryon fraction and CDM fraction are varied. By running the MCMC analyses, we find that the inferred parameters are consistent with the fiducial values when there is no interaction, but are non-negligibly biased by nonzero \logG. Especially, these parameter biases exhibit interesting patterns. To understand this feature, we show the power spectrum in the right plot where there is an interesting trend that the power spectra derived from the narrow band observations are horizontally shifted to the left due to the delayed decoupling time as the \logG\, increases, giving rise to the unique patterns in the left plot.

\begin{figure}
\includegraphics[width=9cm]
{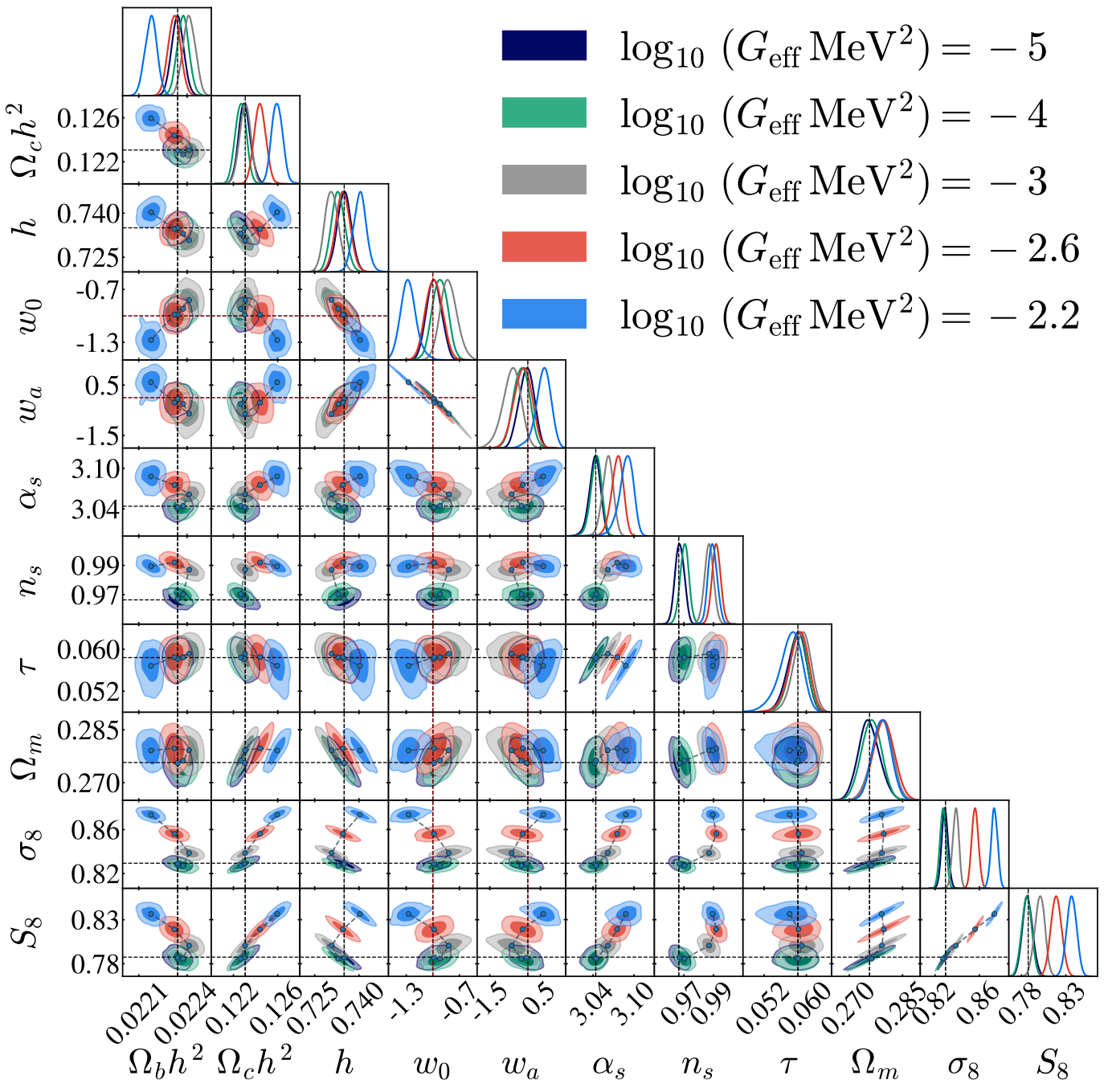}
\caption{Parameter biases inferred from the joint dataset combining both the HI and the CMB. The joint data set is generated with the late-universe measurements of the parameters $h$ and $S_8$ and other fiducial parameters. The joint data sets can yield more stringent contours for different parameters.}
\label{cmb21cmget}
\end{figure}

\begin{figure}
\includegraphics[width=9cm]
{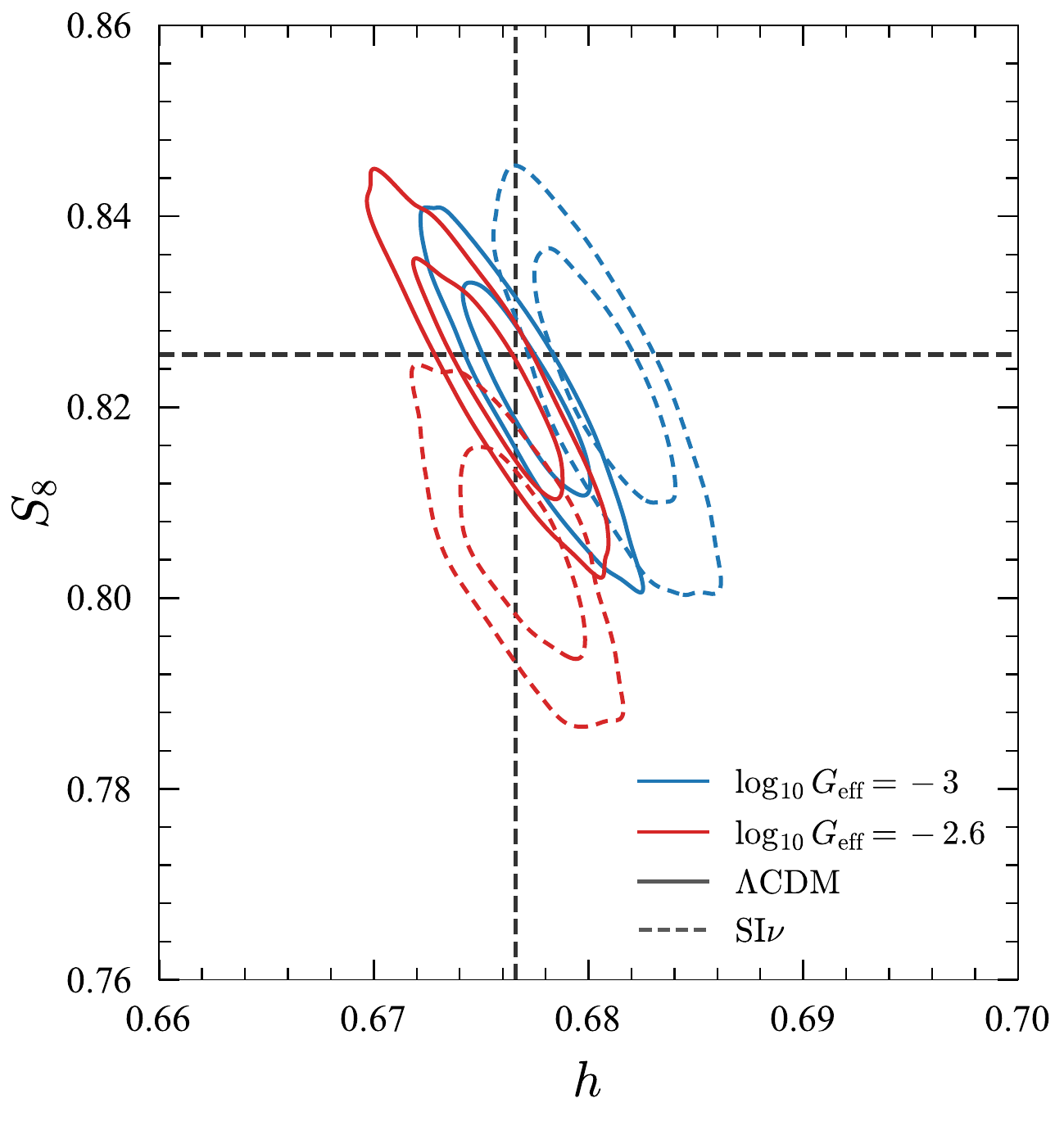}
\caption{The self-interacting neutrino model as an effective solution to both the Hubble and $S_8$ tensions. The contours are derived from the joint data set.}
\label{bothtensionsnew}
\end{figure}

\begin{figure*}
\includegraphics[width=8.9cm]
{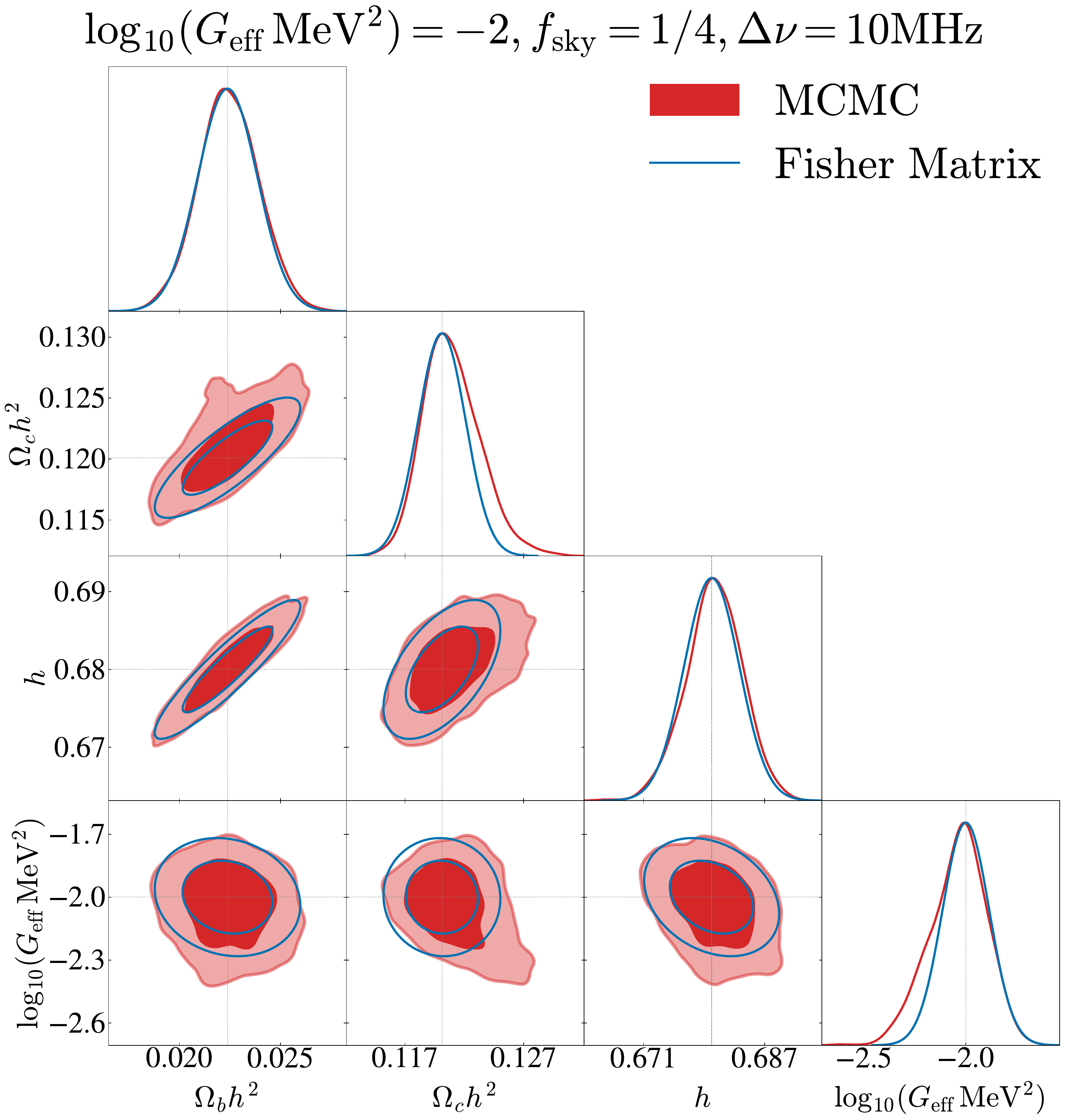}
\includegraphics[width=8.9cm]
{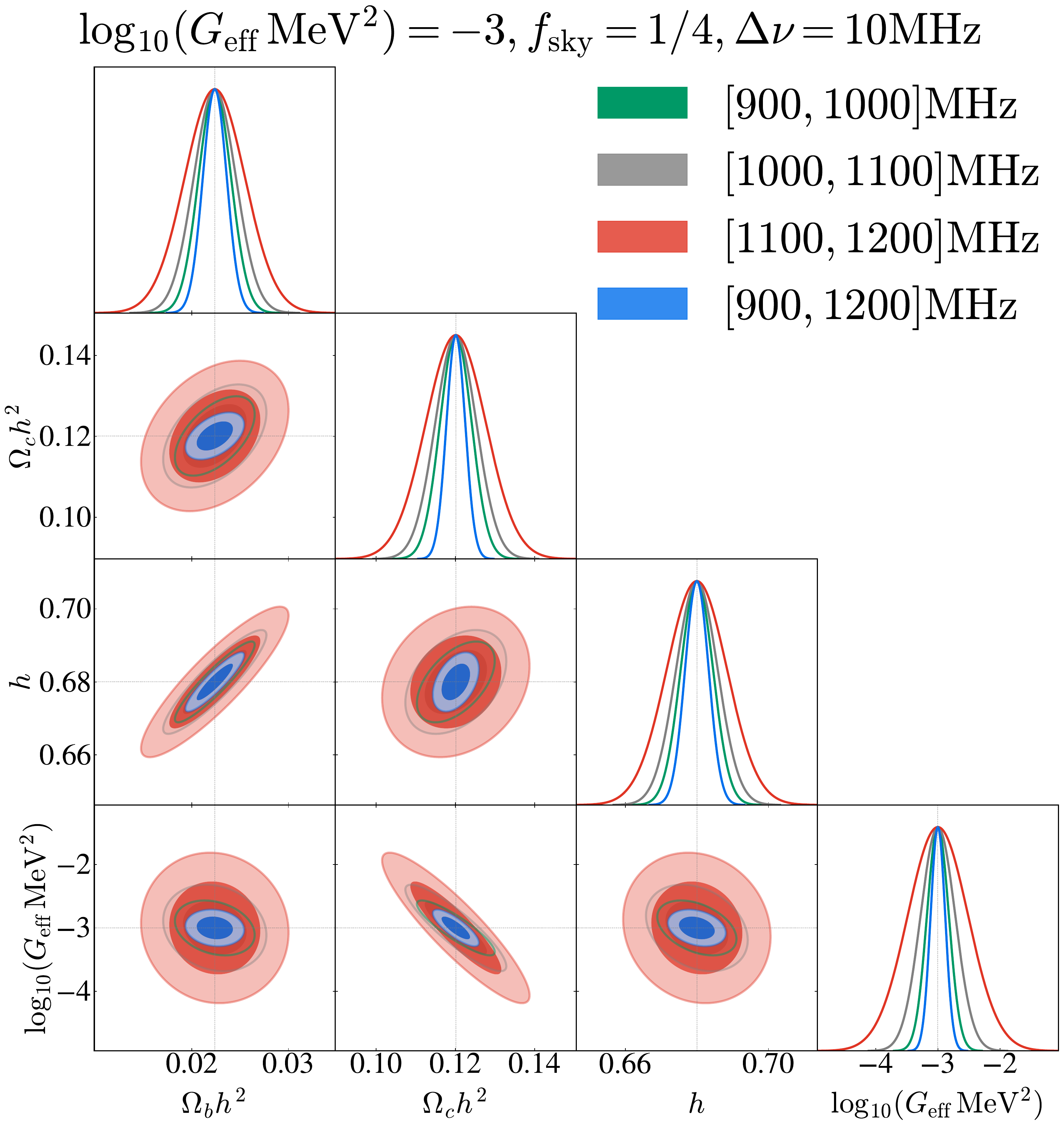}
\caption{(Left) Validation of the Fisher Matrix calculations. We test the parameter inference with the mock data generated at \logG\,$=-2$ and assume the model has a free parameter \logG\, as well. The predicted confidence contours of Fisher matrix calculations are consistent with the posterior distributions from the MCMC analysis. (Right) Parameter constraints from different frequency ranges. We split the frequency coverage into three ranges where parameter pairs show different degeneracy directions.}
\label{fisher_test}
\end{figure*}

In Fig. \ref{cmb21cmget}, we perform the bias test with both the CMB and HI datasets. To study the parameter tensions, we adopt the parameter $S_8=\sigma_8\sqrt{\Omega_m/0.3}$~\cite{s8definition}. We set the fiducial values $(h, S_8)^{\rm high\mbox{-}z}$ to be consistent with the late-Universe measurements as indicated by the dashed lines. 

For both cases, the contours at \logG\,=$-5$ are consistent with the fiducial values when the self-interacting strength is quite mild. As the self-interaction strengths increase, all the parameters start to deviate from the fiducial values, manifesting a characteristic parameter-bias pattern which quantifies the parameter differences between the $\Lambda$CDM and self-interacting model at a given interaction strength. 

For a specific interaction case, we can define a parameter-pair bias-vector by connecting a center of the colored contour to the fiducial values for a parameter pair. For example, the parameter bias for $h, S_8$ is $\overrightarrow{\Delta b}=(\Delta h, \Delta S_8)$. The bias vectors depend on fiducial values but we can choose $\overrightarrow{\Delta b}(\textbf{P})\sim\overrightarrow{\Delta b}$ as a starting point for the iteration. Therefore, we can estimate the parameter values of $h^{\ast}, S_8^{\ast}$ expected from the SI$\nu$ model by iteratively solving $(h^{\ast}, S_8^{\ast})+\overrightarrow{\Delta b}(h^{\ast}, S_8^{\ast})=(h, S_8)^{\rm high\mbox{-}z}$.

To validate this estimation, we investigate SI$\nu$ model with a specific interaction strength at \logG\,$=-3$ and \logG\,$=-2.6$. We first estimate the expected $(h^{\ast}, S^{\ast}_8)$ values with only one iteration and generate the mock 21 cm data with a fiducial parameter set $P^{\ast}=\{$\logG$, h^{\ast}, S^{\ast}_8\}$. We then run the Bayesian analyses with both the $\Lambda$CDM and SI$\nu$ models, respectively. Fig. \ref{bothtensionsnew} shows that the contours inferred from $\Lambda$CDM and SI$\nu$ models. The relative locations of the two contours demonstrate that 
the SI$\nu$ model can shift the inferred $H_0$ or $S_8$ in the directions required to alleviate both tensions. This provides a promising indication that neutrino self-interactions may help reconcile the discrepant measurements. However, this does not by itself establish the SI$\nu$ model as a complete solution: the corresponding shifts and degeneracies in the remaining cosmological parameters must also provide an acceptable fit to the other cosmological observations. Demonstrating an effective solution therefore requires a joint analysis of the relevant datasets in the full cosmological parameter space.

\section{Forecasts with varied experimental settings}
\label{futureconstraints}
In the previous sections, we have studied the constraints on the \siv s with fixed experimental settings. Next, we explore how to improve the constraining power if the configuration parameters are adjusted. 

To speed up the calculations, we adopt the Fisher Matrix (FM) formalism as discussed in~\cite{ula1}. We use both approaches to make constraints on the parameters and validated that the FM constraints are consistent with the MCMC results (the left plot of Fig. \ref{fisher_test}). Thus, in the following calculations, we adopt the FM approach to forecast the parameter constraints. 

We first split the full frequency coverage into two different regions and study the constraining power for each frequency range. It is interesting to notice that the degeneracy directions of the parameter pairs can be changed at different redshift ranges as seen from the right panel of Fig. \ref{fisher_test}. This implies that a broad frequency coverage contains the time evolution information of the dark matter fluctuations and can break the degeneracies among the parameters.   

\begin{figure*}
\includegraphics[width=18cm]
{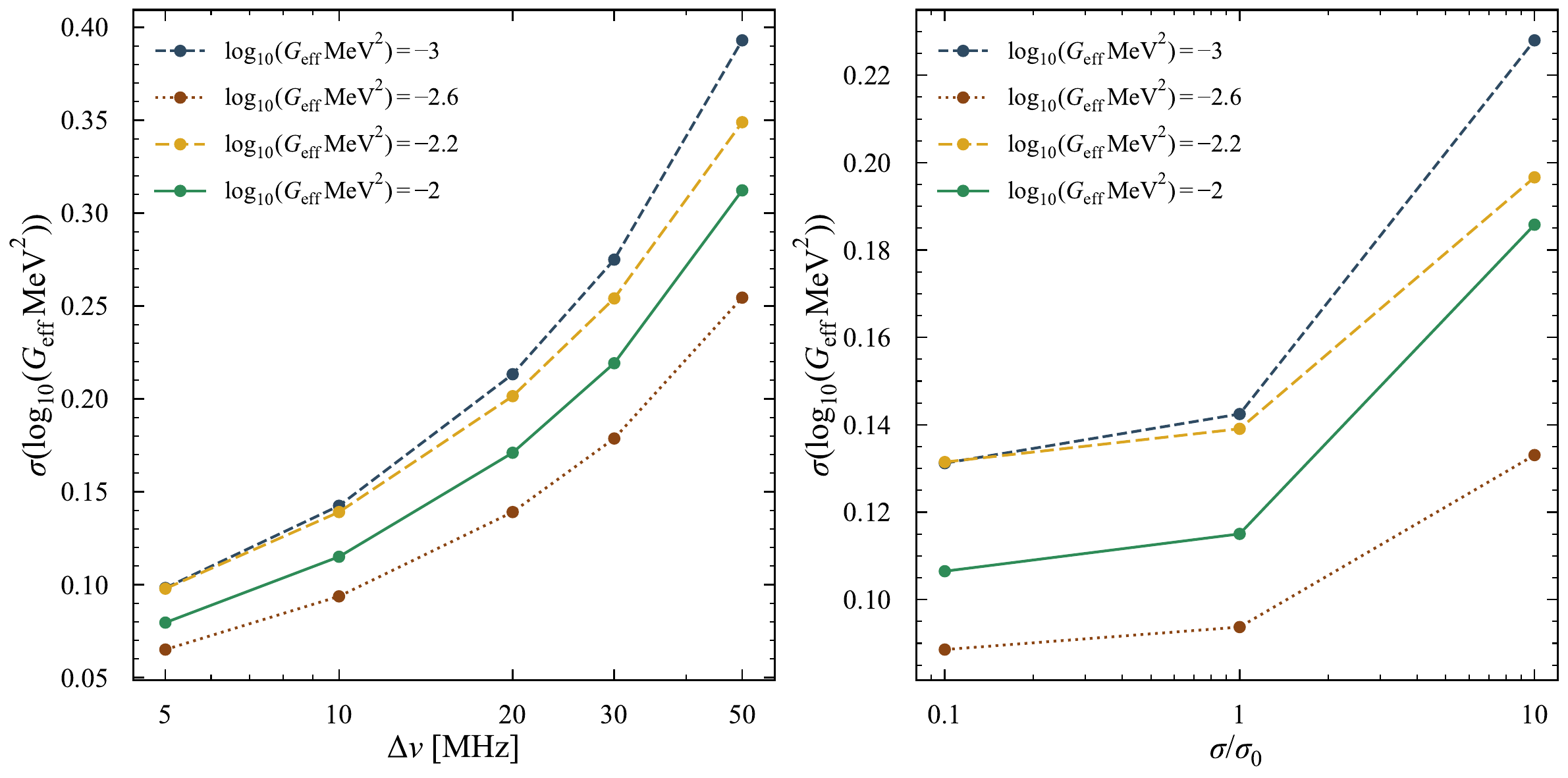}
\caption{Fisher Matrix forecasts for variations of experimental specifications. We show the impact of frequency resolution $\Delta\nu$, and the instrumental noise on the statistical errors of the self-interaction strengths \logG. In the right plot, the white noise level is referred to as $\sigma$. We investigate the noise impact with respect to the reference noise level $\sigma_0$.}
\label{forecasts}
\end{figure*}

The optimal frequency resolution of a 21 cm experiment is usually determined by the requirement of foreground removal~\cite{bingo_resolu}. Instead, we need to check further if the same frequency resolution would yield the optimal constraints on the interaction strengths. We employ the FM calculations with different frequency resolutions from $\Delta\nu=5$ to 50 MHz and find that the errors on the interaction strengths can be roughly reduced by a factor two as the resolution is decreased from 20 MHz to 10 MHz as seen from Fig. \ref{forecasts}. This result is quite optimistic and we should point out certain caveats. First, the Limber approximation would break down as the spectral resolution is below 10 MHz as investigated in~\cite{ula1}. Second, the full covariance matrix of the IM band powers should be incorporated rather than the diagonal elements, i.e., the error bars. Conceivably, both factors can compromise the constraints on the interaction strengths and we defer these detailed investigations to future work. 

We also run the FM analyses by varying the sky fractions. The parameter errors roughly follow the scaling of $\sigma\sim 1/\sqrt{f_{\rm sky}}$. This implies that a single-dish intensity mapping experiment in the near future can efficiently survey a large sky area and effectively reduce the statistical uncertainties. We also vary the instrumental noise levels and parameter errors are only mildly changed. This implies that the foreground removal should have higher priority than the noise mitigation. However, we only consider a white noise component in this work. Discussion of other systematic effects such as the 1/$f$ noise and non-Gaussian noise is beyond the scope of this work and we defer it to future work as well. 

We have seen tremendous progress on the 21 cm measurements as both MeerKAT and Canadian Hydrogen Intensity Mapping Experiment (CHIME) have independently detected the auto-power spectra of the 21 cm signals at $z<0.5$~\cite{meerkat} and $z>1$~\cite{chime}. The high-resolution and multifrequency 21 cm measurements in the near future will be crucial for breakthroughs of neutrino physics. We can combine the CMB measurements from the next-generation experiments with the post-reionization 21 cm measurement to further enhance the detectability of neutrino self-interactions~\cite{jointcmband21cm}.

\section{Conclusions}
\label{conclusion}

In the minimal Standard Model, neutrinos are massless whereas neutrino oscillation experiments establish that at least two mass eigenstates are nonzero. Particle physicists and cosmologists have proposed new theories to address the neutrino mass problem and these new theories also imply that neutrinos may have self-interactions. In this work, we investigated the late-Universe signatures due to the self-interacting neutrinos.

We have generated the modified background evolution and perturbations by self-interacting neutrinos and incorporated these effects into the 21 cm brightness temperature fluctuations. We also calculated the multifrequency power spectra of the projected 21 cm fields in narrow frequency bands covering the post-reionization epochs. 
We considered a single-dish multifrequency 21 cm experiment and a CMB-S4-like CMB experiment in the future and constructed the likelihood functions for both observations.
We established the Bayesian framework to infer the coupling strengths injected into the mock data and validated that the cosmological parameters can be correctly recovered by the MCMC analyses. 

The self-interaction signals can contribute biases to different parameters if they are not taken into account in the models. We determined the specific parameter biases at different coupling strengths and found that these bias information may help alleviate the cosmological tensions. 

We adopted the Fisher Matrix formalism to check how the experimental settings can change the constraints on the self-interaction coupling strengths. These information will be valuable for the instrumental designs of the intensity mapping experiments.

\section*{Acknowledgment}

C. F. is supported by the starting grant of the University of Science and Technology of China. F.~B.~A. acknowledges support from the National Natural Science Foundation of China (NSFC) under Grant No.~W2631005, as well as support from the University of Science and Technology of China, the Chinese Academy of Sciences. We acknowledge the usages of the public codes \texttt{CLASS-PT}. 

\bibliography{siv}
\end{document}